\documentclass[10pt,twocolumn]{extarticle}
\usepackage[margin=0.55in,top=0.45in,bottom=0.5in,columnsep=0.22in]{geometry}
\usepackage{amsmath,amssymb,amsthm,bm,booktabs,url}
\usepackage[T1]{fontenc}
\usepackage{enumitem}
\usepackage{tikz,quantikz}
\usetikzlibrary{positioning}
\usepackage{xcolor,listings}
\definecolor{codegray}{gray}{0.95}
\definecolor{codecomment}{rgb}{0.0,0.45,0.0}
\definecolor{codekw}{rgb}{0.0,0.0,0.6}
\newcommand{\pkgname}{QuantumPoissonHomogenization}
\newcommand{\libname}{quantumpoissonhomogenization}
\setlist{leftmargin=1.1em,itemsep=1pt,topsep=2pt,parsep=0pt}
\newcommand{\norm}[1]{\lVert #1\rVert}
\newcommand{\mat}[1]{\mathbf{#1}}
\newtheorem{theorem}{Theorem}
\newtheorem{proposition}[theorem]{Proposition}

\title{\vspace{-1.6em}\textbf{Multiplexed State Preparation by CORDIC Arithmetic\\ for the Periodic Poisson Isometry}\vspace{-0.6em}}
\author{Krishnan Suresh\\ \small Department of Mechanical Engineering, University of Wisconsin--Madison\\ \small \texttt{ksuresh@wisc.edu}}
\date{\vspace{-1.2em}}

\begin{document}
\maketitle

\begin{abstract}
In a quantum linear solver for a two-dimensional periodic Poisson problem on
an $N \times N$ mesh of bilinear elements, preconditioned by the Laplacian, the
preconditioned operator is block-encoded through a matrix $\mat V$.
Under the Fourier transform, $\mat V$ is block diagonal, with one unit vector
of length $8$ per wavenumber, given in closed form by trigonometric functions of
the wavenumber. To block-encode $\mat V$, we therefore need a multiplexed state
preparation: a circuit that prepares this vector for all $N^2$ wavenumbers at
once. In the two standard constructions of such a circuit, a multiplexor with
$3N^2$ rotations and a lookup in a quantum read-only memory (QROM) with
$O(N\sqrt b)$ Toffoli gates for $b$-bit angles, the angles are tabulated
classically, and the cost grows with $N$.

In this paper, we give a circuit that computes the vector from the bits of the
wavenumber instead of from a table. The circuit works in fixed-point
arithmetic, in which each real number is represented by an integer $Z$ in a
register and read as $Z/2^F$, so that the gate count depends only on the number $F$
of fractional bits, which is chosen for the required accuracy. In Part 1, the entries of the vector are computed as
such integers with CORDIC rotation mode, which needs only shifts and additions.
In Part 2, these integers are converted into amplitudes with two CORDIC
vectorings, whose decision bits control the rotations directly, so that no
division, square root, or angle register is needed. At $N = 32$ and $F = 32$,
the circuit uses $23{,}089$ Toffoli gates and $65$ controlled rotations, with a
measured error of $9.0 \times 10^{-9}$. In every case we simulate, the error
is at most $6N\,2^{-F}$, and we prove that it is at most a constant times
$F N\,2^{-F}$.
\end{abstract}

\section{Problem}\label{sec:problem}

In the companion paper \cite{suresh2026preconditioned}, we consider the periodic
Poisson problem on an $N \times N$ mesh of bilinear (Q4) elements, $N = 2^n$,
with stiffness matrix $\mat K = \mat G^{\mathsf T}\mat W\mat G$, where
$\mat G$ maps nodal values to the gradients at the four Gauss points of every
element and $\mat W$ holds the quadrature weights. From these matrices, the
isometry $\mat V = \mat W^{1/2}\mat G(\mat K^{+})^{1/2}$ of the problem is
formed, and it is block-diagonalized by the Fourier transform: for every wavenumber $\bm k = (k_1, k_2) \ne \bm 0$, its
block is a unit vector of length $8$,
\begin{equation}
\hat{\mat V}(\bm k) = e^{\mathrm{i}(\phi_1 + \phi_2)}\,\mat T\,
\frac{\bm c(\bm k)}{\norm{\bm c(\bm k)}_2},
\qquad
\bm c = \Bigl(a,\ b,\ \frac{\zeta}{\sqrt3},\ \frac{\zeta}{\sqrt3}\Bigr),
\label{eq:Vhat}
\end{equation}
with $\phi_j = \pi k_j/N$, $a = \sin\phi_1\cos\phi_2$,
$b = \cos\phi_1\sin\phi_2$, $\zeta = \sin\phi_1\sin\phi_2$, and a fixed unitary
$\mat T$ \cite{suresh2026preconditioned}. Of the three factors in
Equation~\eqref{eq:Vhat}, the phase is applied with $2n$ phase gates on the
bits of $\bm k$, and $\mat T$ is a fixed circuit. What remains is the third
factor, the normalized vector, which is prepared by the wavenumber-controlled
unitary
\begin{equation}
\mathcal Q = \sum_{\bm k} |\bm k\rangle\langle\bm k| \otimes \mathcal Q(\bm k),
\qquad \mathcal Q(\bm k)|0\rangle = \bm c(\bm k)/\norm{\bm c(\bm k)}_2 ,
\label{eq:target}
\end{equation}
on the $2n$ qubits of $\bm k$ and two target qubits, for every
$\bm k \ne \bm 0$. At $\bm k = \bm 0$, the zero mode, $\bm c = \bm 0$ and
Equation~\eqref{eq:target} is undefined; this mode is handled by a flag in the
companion paper. For every other wavenumber, the unitary $\mathcal Q$ of
Equation~\eqref{eq:target} is the focus of this paper: we construct it, bound
its error, and count its gates.

Equation~\eqref{eq:target} is a \emph{multiplexed state preparation}: a
different state for every value of a control register. A single state of this
kind, a vector of length $4$, is prepared in standard state preparation
\cite{mottonen2004transformation,shende2006} with three rotations whose angles
are computed when the circuit is built. There are two standard ways to multiplex it over $\bm k$,
both from a table of the angles computed classically for every wavenumber.
\begin{itemize}
\item \textbf{Multiplexor:} each angle becomes a uniformly controlled
rotation~\cite{mottonen2004transformation}, with $N^2$ rotations for the first
target qubit and $2N^2$ for the second, $3N^2$ in all.
\item \textbf{Table lookup:} the angles are written to registers of $b$ bits
by a lookup in a quantum read-only memory
(QROM)~\cite{babbush2018encoding,low2024trading,berry2019qubitization}, a
circuit of Toffoli and Clifford gates with the table written into it, and are
then applied by rotations. With the select-swap form of the lookup,
$O(N\sqrt b)$ Toffoli gates are needed.
\end{itemize}
In both, $O(N^2)$ classical operations are needed to tabulate the angles, and
the description of the circuit grows as $N^2$, because the $N^2$ vectors are
treated as arbitrary data: only the values of the angles are used, not the
formula that produces them. The vectors here are not arbitrary, however: by
Equation~\eqref{eq:Vhat}, the entries $a$, $b$, and $\zeta$ of $\bm c$ are
products of sines and cosines of $\phi_j = \pi k_j/N$, and these can be
evaluated from the bits of $\bm k$ by arithmetic. We therefore replace the table
by a circuit that computes $\bm c(\bm k)$ from the bits of $\bm k$, coherently
for all wavenumbers, so that the cost depends on $N$ only through the precision
of the arithmetic. Such a circuit has two parts,
$\mathcal Q = \mathcal A^{\dagger}\mathcal R\,\mathcal A$.
\begin{itemize}
\item \textbf{Part 1, computing the bit strings:} $\mathcal A$ computes $a$,
$b$, and $\zeta$ as fixed-point bit strings in registers, from the bits of
$\bm k$
(Section~\ref{sec:part1}).
\item \textbf{Part 2, computing the amplitudes:} $\mathcal R$ prepares
$\bm c/\norm{\bm c}_2$ on the target qubits from these registers and leaves
them unchanged (Section~\ref{sec:part2}); $\mathcal A^{\dagger}$ then clears
them.
\end{itemize}
A direct construction of Part 2 would compute the norm $\norm{\bm c}_2$ with a
square root, divide the entries by it, and compute each rotation angle with an
inverse trigonometric function into an \emph{angle register}, a register whose
bits then control the rotations. Each of these functions is a reversible
arithmetic circuit whose Toffoli count grows as the square of the register
width, against linearly for an addition, and each angle register adds a
register of qubits~\cite{haner2018optimizing}. For the same reason, Sanders et
al.~\cite{sanders2019black} replace the angle register in black-box state
preparation with an inequality test followed by amplitude amplification; in a
multiplexed preparation, however, the number of rounds of amplification is set
by the shortest vector, with $\norm{\bm c(\bm k)}_2 \approx \pi/N$ near
$\bm k = \bm 0$, and so grows as $N$. We therefore require the circuit to use no division, square root,
or angle register, so that both parts are built from additions, shifts, and
controlled rotations only. In addition, the cost of the circuit must not depend
on $N$ except through the precision, its work register must return to
$|0\rangle$, and its error
$\delta(\bm k) = \norm{\mathcal Q(\bm k)|0\rangle - \bm c(\bm k)/\norm{\bm
c(\bm k)}_2}_2$ must have a bound. We construct the circuit in
Sections~\ref{sec:part1} and~\ref{sec:part2}, bound its error in
Section~\ref{sec:error}, and count its gates in Section~\ref{sec:cost}, where
we also state the main result, Theorem~\ref{thm:main}, and compare the circuit
with the two standard constructions; its implementation is described in
Section~\ref{sec:implementation}. The principal
symbols used in these sections are listed in Table~\ref{tab:symbols}.

\begin{table*}[t]
\caption{Principal symbols. Bold letters denote vectors and matrices, and
calligraphic letters denote circuits. The problem and the circuit are in the
left columns, and the fixed-point arithmetic and CORDIC in the right columns.
Symbols used in one paragraph only are defined there and not listed.}
\label{tab:symbols}
\centering
\footnotesize
\renewcommand{\arraystretch}{1.15}
\begin{tabular}{@{}lp{0.34\textwidth}lp{0.34\textwidth}@{}}
\toprule
Symbol & Meaning & Symbol & Meaning\\
\midrule
$N$, $n$ & elements per side, $N = 2^n$ &
$F$ & fractional bits: a register value $Z$ reads as $Z/2^F$\\
$\bm k = (k_1, k_2)$ & wavenumber, held on $2n$ qubits &
$u$ & resolution $2^{-F}$ of the registers\\
$\phi_j$ & $\pi k_j/N$ &
$w$ & register width, $F + 4$ bits\\
$\hat{\mat V}(\bm k)$ & block of the isometry at $\bm k$, a unit vector of length $8$ &
$I$ & steps of each CORDIC run, $I = F$\\
$\mat T$ & fixed unitary that maps $\bm c/\norm{\bm c}_2$ to the block &
$\theta_\pm$, $z_\pm$ & $\phi_1 \pm \phi_2$; $\theta_\pm/\pi$, held on $F + 1$ bits\\
$\bm c(\bm k)$ & vector $(a, b, \zeta/\sqrt3, \zeta/\sqrt3)$ prepared at $\bm k$ &
$\alpha_i$, $\tilde\alpha_i$ & $\arctan 2^{-i}$; $\alpha_i/\pi$ rounded to a multiple of $2^{-F}$\\
$a$, $b$, $\zeta$ & $\sin\phi_1\cos\phi_2$, $\cos\phi_1\sin\phi_2$, $\sin\phi_1\sin\phi_2$ &
$\sigma_i$ & direction of step $i$, $\pm 1$, from a sign bit\\
$\mathcal Q$, $\mathcal Q(\bm k)$ & multiplexed unitary; its block at $\bm k$ &
$K$ & gain $\prod_{i<I}(1 + 4^{-i})^{1/2}$\\
$\mathcal A$, $\mathcal R$ & Part 1 (entries as bit strings); Part 2 (amplitudes) &
$R(\theta)$ & $R_y(2\theta)$, whose matrix is the plane rotation by $\theta$\\
$t_0$, $t_1$ & target qubits &
$d_i$ & decision bit of step $i$ of a vectoring, the sign bit of $y$\\
$\delta(\bm k)$ & error $\norm{\mathcal Q(\bm k)|0\rangle - \bm c/\norm{\bm c}_2}_2$ &
$\theta_d$, $\alpha_\Sigma$ & angle encoded by decision bits; $\alpha_\Sigma = \sum_{i<I}\alpha_i$\\
$r$ & norm $(a^2 + b^2)^{1/2}$ of the pair $(a, b)$ &
$\rho$ & norm of the pair of a vectoring\\
$\omega$, $\tau$ & angles of the tree, Equation~\eqref{eq:angles} &
 & \\
$C$ & constant of Proposition~\ref{prop:error} &
$s$ & signed digits of $\sqrt{2/3}\,K$ on $F$ bits\\
\bottomrule
\end{tabular}
\end{table*}

\section{Part 1: Computing the Bit Strings}\label{sec:part1}

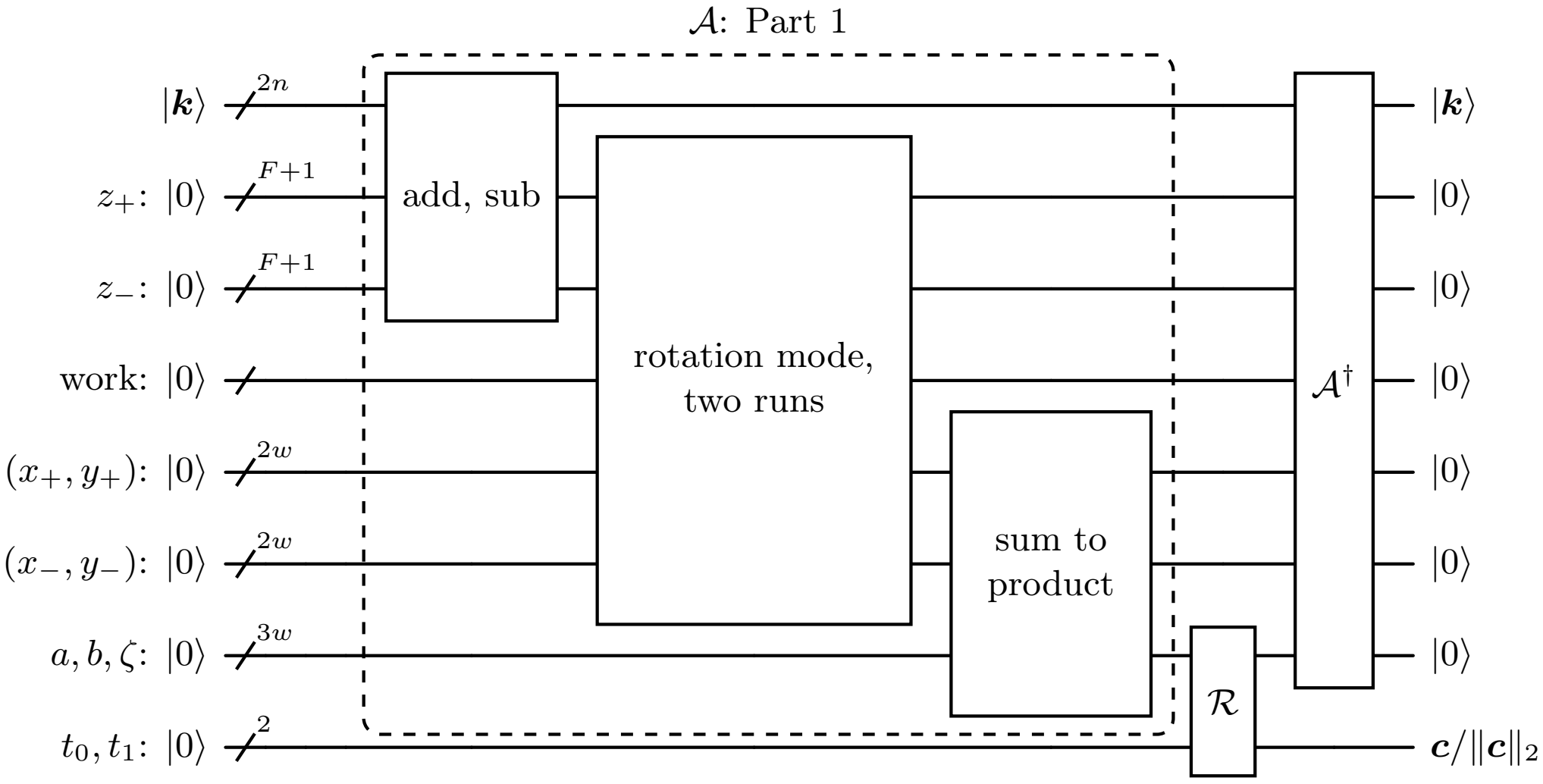
\begin{figure*}[t]
\centering
\begin{quantikz}[row sep={0.8cm,between origins}, column sep=0.35cm, font=\small]
\lstick{$|\bm k\rangle$} & \qwbundle{2n} & & & \gate[3]{\text{add, sub}}\gategroup[7,steps=3,style={dashed,rounded corners,inner xsep=2pt,inner ysep=1pt},label style={label position=above,anchor=north,yshift=0.32cm}]{$\mathcal A$: Part 1} & & & & \gate[7]{\mathcal A^{\dagger}} & \rstick{$|\bm k\rangle$}\\
\lstick{$z_+$: $|0\rangle$} & \qwbundle{F+1} & & & & \gate[5]{\begin{array}{c}\text{rotation mode,}\\ \text{two runs}\end{array}} & & & & \rstick{$|0\rangle$}\\
\lstick{$z_-$: $|0\rangle$} & \qwbundle{F+1} & & & & & & & & \rstick{$|0\rangle$}\\
\lstick{work: $|0\rangle$} & \qwbundle{} & & & & & & & & \rstick{$|0\rangle$}\\
\lstick{$(x_+, y_+)$: $|0\rangle$} & \qwbundle{2w} & & & & & \gate[3]{\begin{array}{c}\text{sum to}\\ \text{product}\end{array}} & & & \rstick{$|0\rangle$}\\
\lstick{$(x_-, y_-)$: $|0\rangle$} & \qwbundle{2w} & & & & & & & & \rstick{$|0\rangle$}\\
\lstick{$a, b, \zeta$: $|0\rangle$} & \qwbundle{3w} & & & & & & \gate[2]{\mathcal R} & & \rstick{$|0\rangle$}\\
\lstick{$t_0, t_1$: $|0\rangle$} & \qwbundle{2} & & & & & & & & \rstick{$\bm c/\norm{\bm c}_2$}
\end{quantikz}
\caption{The registers and stages of $\mathcal Q = \mathcal A^{\dagger}\mathcal R\,\mathcal A$
for one wavenumber $\bm k$, read from left to right; the circuit acts on all
wavenumbers in superposition. Part 1, the operation $\mathcal A$ in the dashed
box, forms the angles $z_\pm = (k_1 \pm k_2)/N$ from the bits of $\bm k$ with an
adder and a subtractor, runs rotation mode once for each angle to write
$(x_\pm, y_\pm) \approx (\cos\theta_\pm, \sin\theta_\pm)$, and writes $a$, $b$,
and $\zeta$ by sum to product. The work register holds the range-reduction
flags and the copies that each step keeps for reversibility. Part 2, the
operation $\mathcal R$ of Figure~\ref{fig:circuit}, prepares $\bm c/\norm{\bm c}_2$
on the two target qubits and leaves $a$, $b$, and $\zeta$ unchanged; its own
work register is not drawn. $\mathcal A^{\dagger}$ then returns every register
except $\bm k$ and the target qubits to $|0\rangle$. The angle registers have
$F + 1$ bits, and each of $x$, $y$, $a$, $b$, and $\zeta$ has $w = F + 4$
bits.}
\label{fig:part1}
\end{figure*}

In Part 1, $a$, $b$, and $\zeta$ are computed for every wavenumber at once, as
integers in fixed-point representation and with additions and shifts only. In
this representation, a register of $w = F + 4$ bits holds an integer $Z$ that
reads as $Z/2^{F}$, with $F$ fractional bits. To compute $a$, $b$, and $\zeta$
with shifts and additions of such integers, we first write them, by the
sum-to-product identities with $\theta_\pm = \phi_1 \pm \phi_2$, as
\begin{equation}
\begin{aligned}
a &= \tfrac12(\sin\theta_+ + \sin\theta_-),\quad
b = \tfrac12(\sin\theta_+ - \sin\theta_-),\\
\zeta &= \tfrac12(\cos\theta_- - \cos\theta_+),
\end{aligned}
\label{eq:s2p}
\end{equation}
so the circuit needs the cosine and sine of two angles that are linear in
$\bm k$. These cosines and sines, and then $a$, $b$, and $\zeta$, are computed in
stages, whose registers and order are shown in Figure~\ref{fig:part1} and
described in the following paragraphs.

\paragraph{The angles.} The first stage forms the two angles $\theta_\pm$,
each held in units of $\pi$, as $z_\pm = (k_1 \pm k_2)/N$ modulo $2$, on $F + 1$
bits in two's complement, so that the register wraps around at multiples of
$2\pi$. In these units, the value $k_1/N$ needs no Toffoli gates, since
$N = 2^n$: the $n$ bits of $k_1$ are copied with CNOT gates into positions
$F - n$ to $F - 1$. With $k_2/N$ placed in the same way, one adder and one
subtractor then form $z_+$ and $z_-$.

\paragraph{Rotation mode.} From these angles, $\cos\theta$ and $\sin\theta$
are computed with CORDIC \cite{volder1959cordic} by rotating the vector $(1, 0)$ through the angle
$\theta$, since the rotated vector is $(\cos\theta, \sin\theta)$. The rotation
is made in $I$ steps, by the fixed angles $\alpha_i = \arctan 2^{-i}$ for
$i = 0, \dots, I - 1$, each in the positive or the negative direction, so that
their signed sum approaches $\theta$. These angles are chosen because a
rotation by one of them needs no multiplication: with $\tan\alpha_i = 2^{-i}$,
\begin{equation}
R(\pm\alpha_i) = \cos\alpha_i
\begin{bmatrix} 1 & \mp 2^{-i}\\ \pm 2^{-i} & 1 \end{bmatrix},
\label{eq:micro}
\end{equation}
and multiplying a vector $(x, y)$ by the matrix on the right is a shift of the
integers $x$ and $y$ by $i$ bits and two additions. The factor $\cos\alpha_i = (1 + 4^{-i})^{-1/2}$ is the same for
both directions, so it is not applied in each step. The $I$ factors multiply to
$1/K$, where $K = \prod_{i<I}(1 + 4^{-i})^{1/2}$ is the \emph{gain}, and the
steps start from $(1/K, 0)$ instead of $(1, 0)$ to compensate.

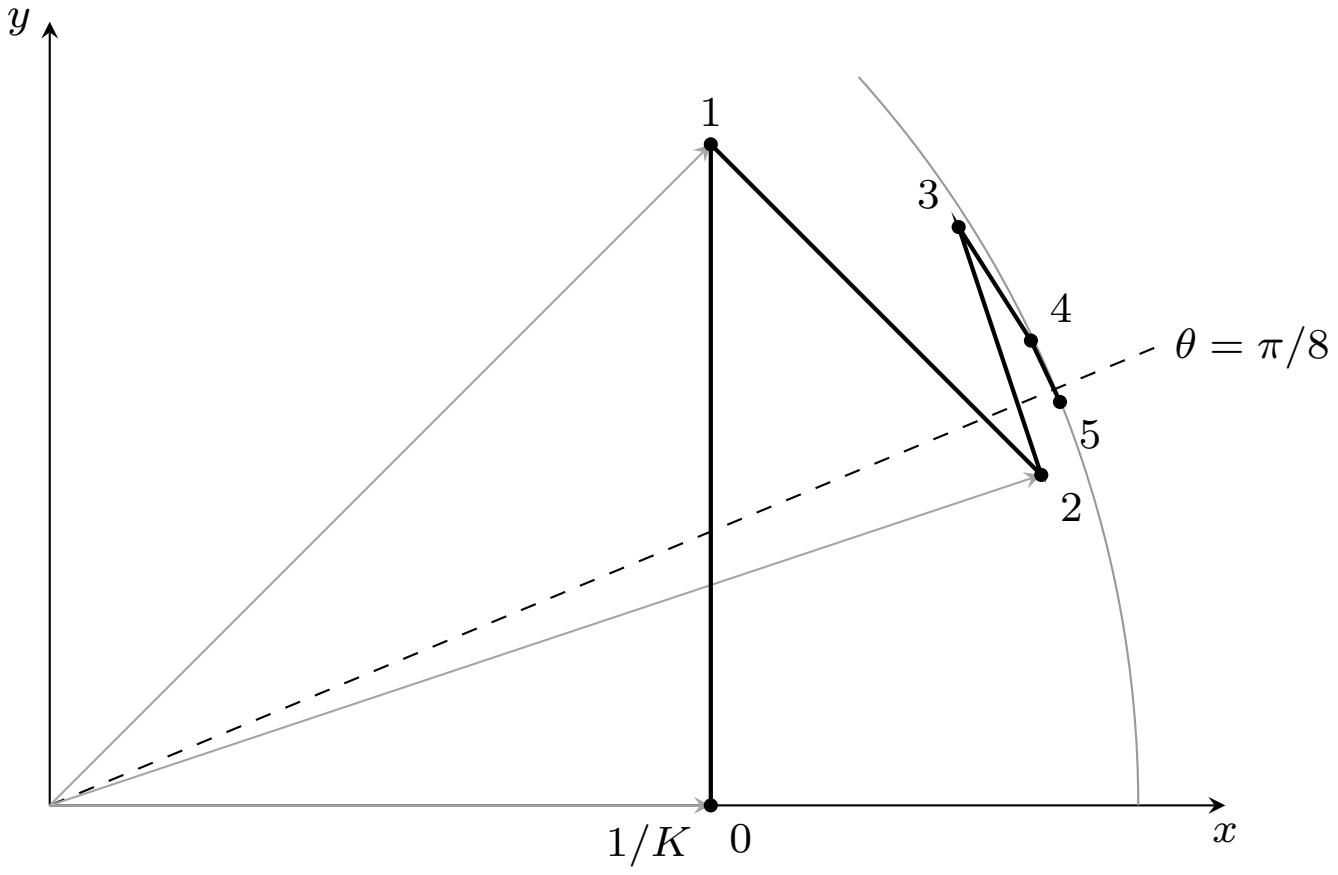
\begin{figure}[t]
\centering
\begin{tikzpicture}[scale=7.2, >=stealth, font=\footnotesize]
\draw[->] (0,0) -- (1.08,0) node[below] {$x$};
\draw[->] (0,0) -- (0,0.72) node[left] {$y$};
\draw[black!40] (1,0) arc[start angle=0, end angle=42, radius=1];
\draw[dashed] (0,0) -- (22.5:1.1) node[right] {$\theta = \pi/8$};
\draw[black!35, ->] (0,0) -- (0.6073,0.0000);
\draw[black!35, ->] (0,0) -- (0.6073,0.6073);
\draw[black!35, ->] (0,0) -- (0.9109,0.3036);
\draw[thick] (0.6073,0.0000) -- (0.6073,0.6073) -- (0.9109,0.3036)
  -- (0.8350,0.5313) -- (0.9014,0.4270) -- (0.9281,0.3706);
\foreach \p/\l/\a in {(0.6073,0.0000)/0/below right, (0.6073,0.6073)/1/above,
  (0.9109,0.3036)/2/below right, (0.8350,0.5313)/3/above left,
  (0.9014,0.4270)/4/above right, (0.9281,0.3706)/5/below right}
  \fill \p circle[radius=0.0065] node[\a] {$\l$};
\node[below left] at (0.6073,0.0000) {$1/K$};
\end{tikzpicture}
\caption{The first five steps of rotation mode for $\theta = \pi/8$, without
rounding. Point $i$ is the vector $(x, y)$ after $i$ steps, starting from
$(1/K, 0)$; the signs $\sigma_0, \dots, \sigma_4$ are $+, -, +, -, -$. Each step rotates
by $\alpha_i$ toward $\theta$, and the length grows from $1/K = 0.607$ toward $1$, the arc of the unit circle.
The angle after step $5$ is $21.8^\circ$, against $22.5^\circ$.}
\label{fig:rotation}
\end{figure}

\paragraph{The steps.} During the steps, an angle register $z$ holds the part
of $\theta$ that remains to be rotated, starting from $z_+$ or $z_-$, and the direction of
each step is chosen from its sign: the direction is $\sigma_i = +1$ if
$z \ge 0$ and $\sigma_i = -1$ if $z < 0$, read from the sign bit of $z$ in two's
complement. With this direction, step $i$ maps
\begin{equation}
(x, y) \mapsto (x - \sigma_i 2^{-i} y,\ y + \sigma_i 2^{-i} x),
\qquad z \mapsto z - \sigma_i\tilde\alpha_i ,
\label{eq:rotmode}
\end{equation}
where $\tilde\alpha_i$ is $\alpha_i/\pi$ rounded to a multiple of $2^{-F}$,
since the register holds angles in units of $\pi$. Each step rotates toward
$\theta$ by an angle about half that of the previous step, so the vector may
pass $\theta$ but returns toward it in the steps that follow, as shown in
Figure~\ref{fig:rotation} for $\theta = \pi/8$.
After $I$ steps, $(x, y) \approx (\cos\theta, \sin\theta)$, with a remaining
angle of at most $\alpha_{I-1} < 2^{1-I}$. With $I = F$ the remaining angle is
of the order of the resolution $2^{-F}$ of the registers. This remaining angle
is one part of the error; the error as a whole, including the truncation of the
shifts, is bounded in Section~\ref{sec:error}.

\paragraph{Range reduction.} The steps reach $\theta$ only if $\theta$ lies within
the largest signed sum of the $\alpha_i$, which is $\sum_i\alpha_i = 1.74$;
rotation mode therefore converges only for $|\theta| \le 1.74$. The angles
$\theta_\pm$, however, take every value in $[-\pi, \pi)$, so an angle such as
$\theta = 3\pi/4$ is out of this range. Such an angle is brought into range by a
shift of $\pi$, which only changes the sign of the result:
\begin{equation}
(\cos\theta, \sin\theta) = -\bigl(\cos(\theta \mp \pi),\ \sin(\theta \mp \pi)\bigr),
\label{eq:range}
\end{equation}
with the upper sign for $\theta \in [\pi/2, \pi)$ and the lower sign for
$\theta \in [-\pi, -\pi/2)$. For an angle in either interval, the circuit
therefore rotates by $\theta \mp \pi$, which lies in $[-\pi/2, \pi/2)$, and
starts the steps from $(-1/K, 0)$ instead of $(1/K, 0)$, so that the result is
negated as in Equation~\eqref{eq:range}. For $\theta = 3\pi/4$, for instance,
the steps rotate $(-1/K, 0)$ by $-\pi/4$ and give
$-(\cos(-\pi/4), \sin(-\pi/4)) = (\cos(3\pi/4), \sin(3\pi/4))$. In the angle
register, which holds $z = \theta/\pi$ on $F + 1$ bits in two's complement, this
reduction needs no Toffoli gates. The sign bit of $z$ has weight $-1$, so
flipping it changes $z$ by $-1$ if $z \ge 0$ and by $+1$ if $z < 0$, which is
the shift of $\theta$ by $\mp\pi$ modulo $2\pi$. The two leading bits of $z$, the
sign bit and the bit of weight $1/2$, are $01$ for $z \in [1/2, 1)$, $10$ for
$z \in [-1, -1/2)$, and $00$ or $11$ otherwise, so the flag that selects the
reduction is their exclusive or, written with two CNOT gates. Under this flag,
the sign bit of $z$ is flipped with one CNOT gate, and the start value
$\pm 1/K$, a constant, is written with X and CNOT gates.

\paragraph{Reversibility.} After the reduction, each step overwrites $x$, $y$,
and $z$. To keep the
circuit reversible, each step keeps its sign bit and the shifted copy needed by
its second addition until $\mathcal A^{\dagger}$ clears them
\cite{bennett1973logical}; these copies are most of the work register
(Table~\ref{tab:cost}). With these copies kept, the two runs, one for $z_+$ and
one for $z_-$, give the four values needed in Equation~\eqref{eq:s2p}.

\paragraph{Sum to product.} From these four values, Equation~\eqref{eq:s2p} is
evaluated with three additions of registers shifted by one bit, since each
factor $\tfrac12$ is a shift of the integer $Z$. Only $a$, $b$, and $\zeta$ are
formed: the factor $1/\sqrt3$ of the entries of $\bm c$ is not computed, but
applied as a constant in Part 2 (Section~\ref{sec:part2}).

\paragraph{Example.} We follow these stages for $N = 16$, $F = 12$, and
$\bm k = (3, 1)$, so that $\theta_+ = \pi/4$ and $\theta_- = \pi/8$, with
registers of $w = 16$ bits. The
resolution of the registers is $u = 2^{-12} = 2.4 \times 10^{-4}$, so the
computed values should agree with the exact ones to a few units of $u$. After
rotation mode, the registers hold
$(\cos\theta_+, \sin\theta_+) = (0.70752, 0.70605)$ and
$(\cos\theta_-, \sin\theta_-) = (0.92334, 0.38257)$, against the exact
$(0.70711, 0.70711)$ and $(0.92388, 0.38268)$: errors of
$1.1 \times 10^{-3}$ and $5.5 \times 10^{-4}$ in the $2$-norm, or $4.6u$ and
$2.3u$. After sum to product, the registers hold
\begin{equation}
\begin{aligned}
a &= 0.54419: && \texttt{0000100010110101},\\
b &= 0.16187: && \texttt{0000001010010111},\\
\zeta &= 0.10791: && \texttt{0000000110111010},
\end{aligned}
\label{eq:example}
\end{equation}
against the exact $0.54490$, $0.16221$, and $0.10839$, errors of $2.9u$,
$1.4u$, and $2.0u$. These bit strings, the integers $Z$ of the three values in
binary, are basis states of the three registers; the state has one such triple
for every wavenumber. They are converted into amplitudes in
Section~\ref{sec:part2}.

\section{Part 2: Computing the Amplitudes}\label{sec:part2}

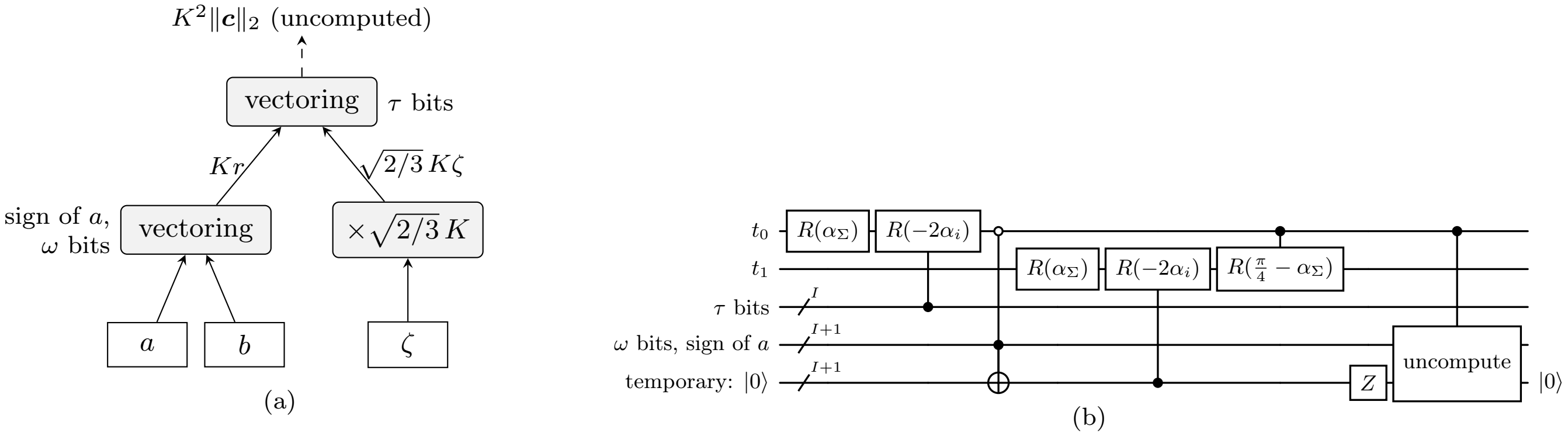
\begin{figure*}[t]
\centering
\begin{minipage}[b]{0.38\textwidth}
\centering
\begin{tikzpicture}[
  font=\small, >=stealth,
  reg/.style={draw, minimum width=0.9cm, minimum height=0.5cm},
  vec/.style={draw, rounded corners=2pt, minimum width=1.7cm, minimum height=0.55cm, fill=black!5},
  bits/.style={font=\footnotesize, inner sep=1pt}]
\node[reg] (v0) at (0,0) {$a$};
\node[reg] (v1) at (1.1,0) {$b$};
\node[reg] (v2) at (2.95,0) {$\zeta$};
\node[vec] (n10) at (0.55,1.3) {vectoring};
\node[vec] (n11) at (2.95,1.3) {$\times\sqrt{2/3}\,K$};
\node[vec] (n00) at (1.75,2.75) {vectoring};
\draw[->] (v0) -- (n10); \draw[->] (v1) -- (n10);
\draw[->] (v2) -- (n11);
\draw[->] (n10) -- node[left, bits] {$Kr$} (n00);
\draw[->] (n11) -- node[right, bits] {$\sqrt{2/3}\,K\zeta$} (n00);
\draw[->, dashed] (n00) -- ++(0,0.75) node[above, bits] {$K^2\norm{\bm c}_2$ (uncomputed)};
\node[bits, left=2pt of n10, align=right] {sign of $a$,\\ $\omega$ bits};
\node[bits, right=2pt of n00] {$\tau$ bits};
\node[font=\footnotesize] at (1.5,-0.65) {(a)};
\end{tikzpicture}
\end{minipage}\hfill
\begin{minipage}[b]{0.60\textwidth}
\centering
\scalebox{0.78}{\begin{quantikz}[row sep={0.55cm,between origins}, column sep=0.1cm, font=\small]
\lstick{$t_0$} & \gate{R(\alpha_\Sigma)} & \gate{R(-2\alpha_i)} & \octrl{4} & & & \ctrl{1} & & \ctrl{3} & \\
\lstick{$t_1$} & & & & \gate{R(\alpha_\Sigma)} & \gate{R(-2\alpha_i)} & \gate{R(\tfrac{\pi}{4} - \alpha_\Sigma)} & & & \\
\lstick{$\tau$ bits} & \qwbundle{I} & \ctrl{-2} & & & & & & & \\
\lstick{$\omega$ bits, sign of $a$} & \qwbundle{I+1} & & \ctrl{1} & & & & & \gate[2]{\text{uncompute}} & \\
\lstick{temporary: $|0\rangle$} & \qwbundle{I+1} & & \targ{} & & \ctrl{-3} & & \gate{Z} & & \rstick{$|0\rangle$}
\end{quantikz}}\\[-0.2em]
{\footnotesize (b)}
\end{minipage}
\caption{The circuit $\mathcal R$ for $\bm c = (a, b, \zeta/\sqrt3,
\zeta/\sqrt3)$. Panel (a) shows the arithmetic; read the arrows upward. The
value $Kr$, with $r = (a^2 + b^2)^{1/2}$, is passed from the vectoring of
$(a, b)$ to the root; no vectoring is needed for the two equal hourglass
entries, and $\sqrt{2/3}\,K\zeta$, with the same gain, is formed by a constant
product; the angle of the root pair is given by the root vectoring. Only the
decision bits of $\omega$ and $\tau$ and the sign bit of $a$ are passed from the
arithmetic to the rotation stage. Panel (b) shows the rotation stage. Each gate
with index $i$ represents $I$ gates, one per decision bit. Qubit $t_0$ is
rotated by the $\tau$ bits. The Toffoli column copies the $\omega$ bits and the
sign bit of $a$ into temporary qubits when $t_0 = 0$, so that the rotations of
$t_1$, and the $Z$ gate on a temporary qubit that restores the sign of $a$, act
only on that branch;
the rotation $R(\pi/4 - \alpha_\Sigma)$ controlled by $t_0$ completes the fixed
angle $\pi/4$ of the hourglass node. The temporary qubits are uncomputed by
measurement with a phase correction controlled by $t_0$.}
\label{fig:circuit}
\end{figure*}

In Part 2, the bit strings of $a$, $b$, and $\zeta$ from Part 1 are converted
into the amplitudes of the two target qubits $t_0$ and $t_1$. For every
wavenumber, the circuit must carry out the map
\begin{equation}
|a\rangle|b\rangle|\zeta\rangle\,|00\rangle \mapsto
|a\rangle|b\rangle|\zeta\rangle \otimes
\frac{a|00\rangle + b|01\rangle + \tfrac{\zeta}{\sqrt3}|10\rangle
+ \tfrac{\zeta}{\sqrt3}|11\rangle}{\norm{\bm c}_2},
\label{eq:part2}
\end{equation}
where $|a\rangle$ is the basis state of the register that holds the integer of
$a$, and the target qubits are written in the order $|t_0 t_1\rangle$. The
entries are data in registers on the left of Equation~\eqref{eq:part2} and
amplitudes on the right: in the example of Section~\ref{sec:part1}, the integer
of $a = 0.54419$ becomes the amplitude $a/\norm{\bm c}_2 = 0.94703$ of
$|00\rangle$. These amplitudes are set by rotations of the target qubits,
as in the binary-tree decomposition of standard state preparation:
$t_0$ is rotated by an angle $\tau$ that divides the norm between the pair
$(a, b)$ and the pair $(\zeta/\sqrt3, \zeta/\sqrt3)$, and $t_1$ is rotated by an
angle $\omega$ within the first pair or by $\pi/4$ within the second. Each of
these angles is the angle of a pair of numbers, so the task is reduced to
computing the angle of a pair from register values, without a division or a
square root, and applying it as a rotation. With CORDIC vectoring, the angle of
a pair is obtained as a sequence of decision bits, one per step, and these bits
control fixed rotations of a target qubit directly. Below, we treat one pair,
the tree of pairs, and the rotation stage, and then continue the example of
Section~\ref{sec:part1}; the arithmetic and the rotation stage are shown in
Figure~\ref{fig:circuit}.

\paragraph{One pair.} Consider a pair $(x_0, y_0)$ of register values, not
normalized and of either sign, with norm $\rho = (x_0^2 + y_0^2)^{1/2} > 0$. The
state to prepare on one qubit is the normalized pair,
\begin{equation}
\frac{x_0}{\rho}\,|0\rangle + \frac{y_0}{\rho}\,|1\rangle = R(\theta)|0\rangle,
\qquad \theta = \operatorname{atan2}(y_0, x_0),
\label{eq:pair}
\end{equation}
where $R(\theta) = R_y(2\theta)$, whose matrix is the plane rotation by
$\theta$ of Equation~\eqref{eq:micro}. The state depends only on the angle
$\theta$ of the pair, not on its norm $\rho$. The circuit therefore needs to
compute an angle and apply it as a rotation, and it does not need to divide by
$\rho$.

\paragraph{Vectoring.} This angle is computed by CORDIC in vectoring mode
\cite{volder1959cordic}, with the steps of Equation~\eqref{eq:micro}; the
direction of each step is now chosen from the sign of $y$, so that the steps
rotate the pair onto the positive $x$ axis. The \emph{decision bit} $d_i$ of
step $i$ is the sign bit of $y$, equal to $1$ if $y < 0$ and $0$ otherwise. With
the direction $\sigma_i = 1 - 2d_i$, step $i$ maps
\begin{equation}
(x, y) \mapsto (x + \sigma_i 2^{-i} y,\ y - \sigma_i 2^{-i} x),
\label{eq:vecmode}
\end{equation}
with arithmetic (floor) shifts of the integers $x$ and $y$. Each step rotates the pair by $-\sigma_i\alpha_i$,
so after $I$ steps the pair has been rotated by $-\theta_d$, where
\begin{equation}
\theta_d = \sum_{i<I} (1 - 2d_i)\,\alpha_i = \alpha_\Sigma - 2\sum_{i<I} d_i\,\alpha_i ,
\qquad \alpha_\Sigma = \sum_{i<I}\alpha_i .
\label{eq:theta}
\end{equation}
The rotated pair lies near the positive $x$ axis, so $\theta_d$ approximates
$\theta$. This approximation holds only within the convergence range
$\sum_i\alpha_i = 1.74$ of Section~\ref{sec:part1}, which covers
$|\theta| \le \pi/2$ but not the left half-plane, so $x_0 \ge 0$ is required;
this is arranged in the tree below. Vectoring is suited to the
circuit for two reasons.
\begin{itemize}
\item \textbf{Angle in the signs:} by Equation~\eqref{eq:theta}, the decision
bits encode $\theta_d$, one bit per step, so no register holds the angle.
\item \textbf{Norm without a square root:} each step multiplies the length of
the pair by $(1 + 4^{-i})^{1/2}$, as in rotation mode, so the final $x$
register holds $x_I \approx K\rho$, the norm times the gain.
\end{itemize}

\paragraph{From decision bits to a rotation.} The angle $\theta_d$ encoded by
the decision bits is applied as a rotation without being computed, since
rotations about one axis add, $R(\alpha)R(\beta) = R(\alpha + \beta)$; by
Equation~\eqref{eq:theta},
\begin{equation}
R(\theta_d) = R(\alpha_\Sigma)\prod_{i<I} R(-2\alpha_i)^{d_i} :
\label{eq:ctrlrot}
\end{equation}
the fixed rotation $R(\alpha_\Sigma)$ followed by the rotations $R(-2\alpha_i)$, each
controlled by its decision bit, as in Burge et al.~\cite{burge2024quantum}. The
angles $\alpha_\Sigma$ and $\alpha_i$ are known when the circuit is built, so the circuit
applies $R(\theta_d)$ with no arithmetic on $\theta_d$. The decision bits must
therefore remain available until the rotations are applied: to keep the
circuit reversible, each step keeps its bit $d_i$ and the shifted copy of $x$
until the uncomputation \cite{bennett1973logical}.

\paragraph{The tree.} With one pair handled in this way, a vector of length
$4$ is normalized by normalizing pairs at two levels, as in the binary-tree decomposition of standard state
preparation \cite{grover2002creating,mottonen2004transformation}. The pair
$(a, b)$ has norm $r = (a^2 + b^2)^{1/2}$, and the hourglass pair
$(\zeta/\sqrt3, \zeta/\sqrt3)$ has norm $\sqrt{2/3}\,\zeta$. In terms of these
norms, the normalized vector factors as follows, with the first factor of each
term on $t_0$ and the second on $t_1$:
\begin{equation}
\frac{\bm c}{\norm{\bm c}_2} = \cos\tau\,|0\rangle
\bigl(\cos\omega\,|0\rangle + \sin\omega\,|1\rangle\bigr)
+ \sin\tau\,|1\rangle\,\frac{|0\rangle + |1\rangle}{\sqrt2},
\label{eq:tree}
\end{equation}
where
\begin{equation}
\omega = \operatorname{atan2}(b, a), \qquad
\tau = \operatorname{atan2}\bigl(\sqrt{2/3}\,\zeta,\ r\bigr).
\label{eq:angles}
\end{equation}
Each angle is the angle of a pair: $\omega$ that of $(a, b)$, and $\tau$ that of
the pair of norms $(r, \sqrt{2/3}\,\zeta)$. The hourglass pair has the angle
$\pi/4$ for every wavenumber, so only $\omega$ and $\tau$ are computed, node by
node, as shown in Figure~\ref{fig:circuit}(a).
\begin{itemize}
\item \textbf{The pair $(a, b)$:} a vectoring gives $\omega$ in its decision
bits and $Kr$ in its $x$ register. Since vectoring requires $x_0 \ge 0$, the
pair is first negated by bitwise complement when $a < 0$, with CNOT gates
controlled by the sign bit of $a$; the negation changes $\omega$ by $\pi$, and
the rotation stage restores the sign.
\item \textbf{The hourglass pair:} its angle is known, so no vectoring is
needed. Its norm must enter the root with the same gain as $Kr$, so the
circuit forms the constant product $\sqrt{2/3}\,K\zeta$ by shifts and additions
over the $s$ signed digits of $\sqrt{2/3}\,K$, the leading digit a copy. Since
$\zeta \ge 0$, no negation is needed for this pair.
\item \textbf{The root:} a second vectoring, of $(Kr, \sqrt{2/3}\,K\zeta)$,
gives $\tau$ in its decision bits, since a common factor does not change the
angle of a pair. Its first entry is nonnegative, so no negation is needed.
\end{itemize}
The two vectorings run in place on the $w$-bit registers of $a$ and $b$, and
the constant product writes $\sqrt{2/3}\,K\zeta$ into a new $w$-bit register;
all three computations are reversed after the rotation stage. Only the decision bits of $\omega$ and $\tau$
and the sign bit of $a$ are used by the rotation stage; the
norms $Kr$ and $K^2\norm{\bm c}_2$ are never read.

\paragraph{The rotation stage.} At each level of the tree, one target qubit is
rotated, as in the uniformly controlled rotations of M\"ott\"onen et
al.~\cite{mottonen2004transformation}, with the angles taken from decision bits
instead of a table. This stage is shown in Figure~\ref{fig:circuit}(b). Qubit
$t_0$ is rotated by $R(\tau)$, applied as in Equation~\eqref{eq:ctrlrot} with
the decision bits of $\tau$ as controls; by Equation~\eqref{eq:theta}, the
rotation is by the angle that these bits encode, which approximates $\tau$.
Qubit $t_1$ must then be rotated by $\omega$ when $t_0 = 0$ and by $\pi/4$ when
$t_0 = 1$. For this, $t_1$ receives the fixed rotation $R(\alpha_\Sigma)$, the
rotations $R(-2\alpha_i)$, each controlled both by its decision bit $d_i$ of
$\omega$ and by $t_0 = 0$, and the rotation $R(\pi/4 - \alpha_\Sigma)$ controlled
by $t_0$, which give
\begin{equation}
\begin{aligned}
t_0 = 0:&\quad R(\alpha_\Sigma)\prod_{i<I} R(-2\alpha_i)^{d_i} = R(\theta_d) \approx R(\omega),\\
t_0 = 1:&\quad R(\alpha_\Sigma)\,R(\tfrac{\pi}{4} - \alpha_\Sigma) = R(\tfrac{\pi}{4}).
\end{aligned}
\label{eq:stage}
\end{equation}
The sign of $a$, removed by the negation, is restored on the same branch: the
branch $t_0 = 0$ is multiplied by $-1$ when $a < 0$, since
$R(\theta + \pi) = -R(\theta)$. Each of these operations has two conditions, and
each is built in the standard way: one Toffoli gate writes the logical AND of
the two conditions into a temporary qubit, which then controls the rotation, or,
for the sign, receives a $Z$ gate. Each temporary qubit is uncomputed by
measurement, with a phase correction by a CZ gate on its two conditions
\cite{babbush2018encoding}. Counting these temporary qubits, the
stage uses $2I + 1$ controlled rotations, $2I$ of them controlled by decision
bits and one, $R(\pi/4 - \alpha_\Sigma)$, controlled by $t_0$, two uncontrolled
rotations, $I + 3$ Toffoli gates, and $I + 2$ temporary qubits. These counts
are those of the general tree in the repository, in which the selection of a
branch by the target qubits above it costs one temporary AND; at this level the
branch is selected by $t_0$ alone, so the stage could be built with $I + 1$
Toffoli gates and $I + 1$ temporary qubits, and the counts given here are an
upper bound.

\paragraph{Example.} We continue the example of Section~\ref{sec:part1}
through these stages, from the bit strings of Equation~\eqref{eq:example}, with
$I = 12$ steps and the resolution $u = 2^{-12}$. Since $a > 0$ in that example,
the sign bit of $a$ is $0$, and the pair $(a, b)$ is vectored without
negation. The
vectoring of
$(a, b)$ ends with $Kr = 0.93506$ in its $x$ register, against the exact
$0.93623$, and the constant product is $\sqrt{2/3}\,K\zeta = 0.14526$,
against $0.14573$: errors of $4.8u$ and $1.9u$. The two vectorings leave the
decision bits $d_0 \dots d_{11}$
\begin{equation}
\begin{aligned}
\omega:&\quad \texttt{011000100101}, && \text{encoded angle } 0.28942,\\
\tau:&\quad \texttt{011010110000}, && \text{encoded angle } 0.15384,
\end{aligned}
\label{eq:example2}
\end{equation}
where each encoded angle is $\alpha_\Sigma - 2\sum_i d_i\alpha_i$ by
Equation~\eqref{eq:theta}, against the exact $\omega = 0.28934$ and
$\tau = 0.15442$: errors of $0.3u$ and $2.4u$. With these bits as controls, the
rotation stage prepares the vector of Equation~\eqref{eq:tree} at the encoded
angles,
\begin{equation}
(0.94709,\ 0.28202,\ 0.10835,\ 0.10835),
\label{eq:example3}
\end{equation}
against $\bm c/\norm{\bm c}_2 = (0.94703, 0.28192, 0.10876, 0.10876)$, an
error of $5.9 \times 10^{-4} = 2.4u$, or $0.15\,N\,2^{-F}$, below the measured
bound $6N\,2^{-F}$. After the rotation stage, the uncomputation clears $Kr$ and
$K^2\norm{\bm c}_2 = 1.55859$ with the rest of the work register. This error,
$2.4u$ at one wavenumber, is one instance of the error $\delta(\bm k)$, which
we bound next.

\section{Error}\label{sec:error}

The error of the example, like that at
every wavenumber, arises because the circuit computes with integers in registers of finite width: $\mathcal
Q(\bm k)|0\rangle$ differs from $\bm c(\bm k)/\norm{\bm c(\bm k)}_2$ by the
error $\delta(\bm k)$ of Section~\ref{sec:problem}. The error arises in
three places. First, rotation mode in Part 1 is stopped after $I$ steps, with
rounded angle constants and truncated shifts, so $a$, $b$, and $\zeta$ carry an
absolute error of a few units of the register resolution $u = 2^{-F}$, as in the
example of Section~\ref{sec:part1}. Second, the entries are normalized in
Part 2, so this absolute error becomes an error relative to $\norm{\bm c}_2$,
and it is magnified for a short vector: at $\bm k = (1, 0)$ and $N = 1024$, for instance,
$\norm{\bm c}_2 = \sin(\pi/1024) = 3.1 \times 10^{-3}$, and an absolute error of
$u$ in $a$ is a relative error of about $330u$. Third, the shifts of each
vectoring in Part 2 are truncated, and the resulting error is passed up the
tree with the norms that the vectoring outputs. These three sources are
combined in Proposition~\ref{prop:error}.

\begin{proposition}[Error]\label{prop:error}
Let $N = 2^n \ge 4$ and $F \ge n$. There is a constant $C$, independent of $N$,
$F$, and $\bm k$, such that for every $\bm k \ne \bm 0$
\begin{equation}
\delta(\bm k) \le \frac{C\,F\,2^{-F}}{\norm{\bm c(\bm k)}_2},
\qquad \norm{\bm c(\bm k)}_2 \ge \sin(\pi/N) \ge \frac{2}{N},
\label{eq:error}
\end{equation}
so that $\delta(\bm k) \le \tfrac12\,C\,F N\,2^{-F}$.
\end{proposition}

\begin{proof}
The argument has five steps.
\begin{itemize}
\item \textbf{Rotation mode:} after $I = F$ steps the remaining angle is at most
$\alpha_{F-1} < 2^{1-F}$, the error from rounding the $F$ angle constants is at
most $F/2$ units of the angle register, and the truncation of the shifts in each
step is at most $\sqrt2\,u$ and is enlarged by at most
$\prod_{j \ge 2}(1 + 4^{-j})^{1/2} = 1.0415$ in the steps that follow. The computed
$(\cos\theta_\pm, \sin\theta_\pm)$ therefore have an error of order $F u$
\cite{hu1992quantization}.
\item \textbf{Sum to product:} by Equation~\eqref{eq:s2p}, the entries are half
sums and half differences of these values, each formed from two operands
shifted by one bit, with a truncation of at most $u/2$ per shift, so
the computed vector $\tilde{\bm c}$ satisfies
$\norm{\tilde{\bm c} - \bm c}_2 \le \delta_{\mathcal A}$, with
$\delta_{\mathcal A}$ of order $F u$.
\item \textbf{One vectoring:} for a pair of norm $\rho \le 2$, which covers
the inputs of the root, scaled by $K$, the error of the direction given by the
decision bits, weighted by $\rho$, and the error of the length $x_I/K$ are each
bounded by the same argument by a constant times $2^{-F}\rho + F u$
\cite{hu1992quantization}, so by a constant times $F u$.
\item \textbf{The tree:} the vectorings are combined at the nodes of the tree.
For a node $\nu$ whose pair has exact direction
$\bm u_\nu$ and norm $\rho_\nu$, and prepared direction $\tilde{\bm u}_\nu$, let
$\varepsilon_\nu = \rho_\nu\norm{\tilde{\bm u}_\nu - \bm u_\nu}_2$. Replacing the
exact angles by the computed ones one node at a time, from the leaves to the
root, changes the prepared vector by $\varepsilon_\nu/\norm{\tilde{\bm c}}_2$
at node $\nu$, since its ancestors are exact and the rotations below it act
unitarily, so the prepared vector differs from
$\tilde{\bm c}/\norm{\tilde{\bm c}}_2$ by at most
$\sum_\nu \varepsilon_\nu/\norm{\tilde{\bm c}}_2$. The hourglass node has an
exact angle. The inputs of the root are the lengths of its two children, each
with an error of order $F u$, and a change $\Delta\bm p$ of a pair changes its
direction, weighted by its norm, by at most $2\norm{\Delta\bm p}_2$. Every
$\varepsilon_\nu$ is therefore of order $F u$.
\item \textbf{Combination:} by the same inequality,
$\norm{\tilde{\bm c}/\norm{\tilde{\bm c}}_2 - \bm c/\norm{\bm c}_2}_2
\le 2\delta_{\mathcal A}/\norm{\bm c}_2$. If
$\delta_{\mathcal A} \le \norm{\bm c}_2/2$, then
$\norm{\tilde{\bm c}}_2 \ge \norm{\bm c}_2/2$, and the two parts add to a
constant times $F u/\norm{\bm c}_2$. Otherwise $\delta(\bm k) \le 2 <
4\delta_{\mathcal A}/\norm{\bm c}_2$ holds because both vectors are unit
vectors. For the lower bound, let $\gamma_j = \sin^2\phi_j$, so that
$\norm{\bm c}_2^2 = \gamma_1 + \gamma_2 - \tfrac43 \gamma_1 \gamma_2$, which is
linear in each $\gamma_j \in [0, 1]$. For $\bm k \ne \bm 0$, one of them, say
$\gamma_1$, is at least $\sin^2(\pi/N)$, and at $\gamma_2 = 0$ and
$\gamma_2 = 1$ the value is $\gamma_1$ and $1 - \gamma_1/3 \ge 2/3$. Hence
$\norm{\bm c}_2 \ge \sin(\pi/N)$, and $\sin(\pi/N) \ge 2/N$.\qedhere
\end{itemize}
\end{proof}

The factor $F$ in Equation~\eqref{eq:error} arises because the truncation
errors of the $F$ steps of each CORDIC run add \cite{hu1992quantization}, and
the factor $N$ because the shortest vectors have norm $\sin(\pi/N)$. From
Proposition~\ref{prop:error} we obtain the form of the error, not a value of
$C$ that would be useful for choosing $F$.

\begin{figure}[t]
\centering
\includegraphics[width=\columnwidth]{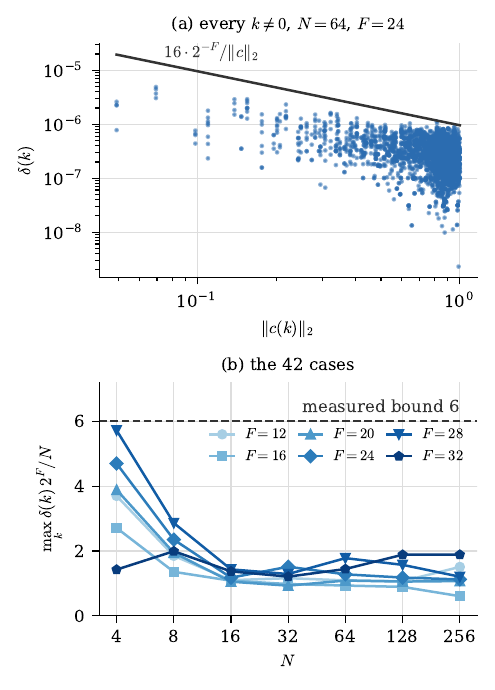}
\caption{The measured error $\delta(\bm k)$ of the circuit, simulated bit by
bit. (a) Every $\bm k \ne \bm 0$ at $N = 64$ and $F = 24$, against
$\norm{\bm c(\bm k)}_2$; every point lies below the line
$16 \cdot 2^{-F}/\norm{\bm c}_2$, so the error is inversely proportional to the
norm of the vector, and the points at the left are the short vectors near
$\bm k = \bm 0$. (b) The largest error over $\bm k$, divided by $N\,2^{-F}$, for
$N = 4$ to $256$ and $F = 12$ to $32$. Every value lies below the measured
bound $6$; the values near $6$ occur only at $N = 4$ and $8$. No bound is
implied for configurations outside these $42$ cases.}
\label{fig:error}
\end{figure}

\paragraph{Measured error.} To obtain a bound with a numerical constant, from
which $F$ can be chosen, we measure the error instead: we simulate Parts 1 and 2
bit by bit for every $\bm k \ne \bm 0$, for $N = 4$ to $256$ and
$F = 12, 16, \dots, 32$, $42$ cases in all; in every case the work register
returns to zero. Of these cases, the error at every wavenumber for $N = 64$ and
$F = 24$ is shown in Figure~\ref{fig:error}(a). It follows the dependence on $1/\norm{\bm c}_2$ of
Proposition~\ref{prop:error}, with $\delta(\bm k)\,\norm{\bm c(\bm k)}_2 \le
16 \cdot 2^{-F}$ at every $\bm k$, and the largest errors occur among the short
vectors. Over all $42$ cases, the largest error at each $N$ and $F$, divided by
$N\,2^{-F}$, is shown in Figure~\ref{fig:error}(b). This ratio is at most $5.73$, reached at $N = 4$,
and at most $1.89$ for $N \ge 16$, and it does not grow systematically with $F$
over this range, although a factor $F$ is allowed by
Proposition~\ref{prop:error}. We take from these cases the measured bound
$6N\,2^{-F}$ stated in Theorem~\ref{thm:main}, an observation, not a theorem; for $N \ge 16$ it exceeds the measured error by a
factor of about $3$.

The error $\delta(\bm k)$ concerns the vector $\bm c/\norm{\bm c}_2$ alone; as a
check of the whole block, $e^{\mathrm{i}(\phi_1+\phi_2)}\mat T\tilde{\bm v}(\bm k)$,
with $\tilde{\bm v}(\bm k) = \mathcal Q(\bm k)|0\rangle$, agrees with
$\hat{\mat V}(\bm k)$, assembled element by element from the Q4 gradient, to
$1.1\times10^{-6}$ at $N = 16$ and $F = 24$, below
$6N\,2^{-F} = 5.7 \times 10^{-6}$. The gates of the circuit that attains this
accuracy are counted in Section~\ref{sec:cost}.

\section{Cost}\label{sec:cost}

The gates of the circuit are mostly Toffoli gates in the additions of $w$-bit
integers, which we count with the adders of Gidney \cite{gidney2018halving}, at
$w - 1$ Toffoli gates per addition, for every stage computed and uncomputed. Each step of rotation mode consists of two additions
of $w$ bits and one update of the angle register, $2(w - 1) + F$ Toffoli gates,
and each step of vectoring of two additions, $2(w - 1)$. With $I = F$ and
$w = F + 4$, the stages add up to the Toffoli count of
Theorem~\ref{thm:main} below. The counts of the individual stages are listed
in Table~\ref{tab:cost} at $N = 1024$ and $F = 45$, for which the measured
error bound $6N\,2^{-F}$ of Section~\ref{sec:error} is $1.7 \times 10^{-10}$.
In this table, the two runs
of rotation mode in Part 1 cost more than the two vectorings of Part 2, and the
counts do not depend on $N$; in the repository, they are checked against the
gate lists of the circuit.

\begin{table}[!htb]
\centering\small
\caption{Toffoli gates of the circuit $\mathcal Q$ at $N = 1024$ and $F = 45$, by stage, compute plus uncompute. Most of the gates are in rotation mode. The
work register holds $5{,}672$ qubits: $5{,}625$ for the arithmetic, mostly the
shifted copies that each step keeps until the uncomputation, and the $47$
temporary bits of the rotation stage. The $20$ qubits of the wavenumber and the
two target qubits are not included.}
\label{tab:cost}
\begin{tabular}{llr}
\toprule
part & stage & Toffoli \\
\midrule
1 & angles $\theta_\pm$: adder and subtractor & $180$ \\
1 & cosines and sines: two rotation-mode runs & $25{,}380$ \\
1 & $a$, $b$, $\zeta$: sum to product & $288$ \\
2 & $\omega$: vectoring of $(a, b)$ & $8{,}640$ \\
2 & $\sqrt{2/3}\,K\zeta$: constant product, $s = 14$ & $1{,}248$ \\
2 & $\tau$: vectoring of $(Kr, \sqrt{2/3}\,K\zeta)$ & $8{,}640$ \\
2 & rotation stage: selection of the $\omega$ bits & $48$ \\
\midrule
 & total & $44{,}424$ \\
\bottomrule
\end{tabular}
\end{table}

\paragraph{Main result.} These counts, with the construction of
Sections~\ref{sec:part1} and~\ref{sec:part2} and the error of
Section~\ref{sec:error}, are collected in Theorem~\ref{thm:main}.

\begin{theorem}\label{thm:main}
Let $N = 2^n \ge 4$ and $F \ge n$. The circuit of
Sections~\ref{sec:part1} and~\ref{sec:part2}, with $F$ fractional bits,
implements Equation~\eqref{eq:target} with a work register of
$2F^2 + 35F + 47$ qubits that returns to $|0\rangle$. It uses
\begin{equation}
20F^2 + 59F + 21 + 2(F + 3)(s - 1)
\label{eq:toffoli}
\end{equation}
Toffoli gates, where $s$ is the number of signed digits of $\sqrt{2/3}\,K$ on
$F$ bits ($s = 14$ at $F = 45$), $2F + 1$ controlled single-qubit rotations,
$2F$ of them controlled by decision bits and one controlled by $t_0$, and $2$
uncontrolled ones; no count depends on $N$. The
error $\delta(\bm k)$ is at most a constant times $F N\,2^{-F}$
(Proposition~\ref{prop:error}), and its
measured maximum over all $\bm k$ is at most $6N\,2^{-F}$ for $N = 4$ to $256$
and $F = 12$ to $32$.
\end{theorem}

\begin{table*}[t]
\centering\small
\caption{Estimated cost of one multiplexed preparation of
$\bm c(\bm k)/\norm{\bm c(\bm k)}_2$ for the three constructions, at the
accuracy $\delta = 1.96 \times 10^{-10}$, with $F$ from
the measured bound of Theorem~\ref{thm:main}, extrapolated beyond $N = 256$.
Read each row across: the construction with the smallest T count is the
cheapest at that $N$. The T counts include the synthesis of the
rotations, which the Toffoli counts and Table~\ref{tab:cost} do not. The
circuit of this paper is counted gate by gate; the multiplexor and the table
lookup are estimated from published cost formulas, not built. No Toffoli gates
or work qubits are used in the multiplexor, so it is not listed in the last four
columns. The rows are written by \texttt{makeTables.py options} in the folder \texttt{papers/multiplexed} of the repository.}
\label{tab:options}
\begin{tabular}{rrrrrrrrr}
\toprule
 & & \multicolumn{3}{c}{T gates} & \multicolumn{2}{c}{Toffoli gates} & \multicolumn{2}{c}{work qubits}\\
\cmidrule(lr){3-5}\cmidrule(lr){6-7}\cmidrule(lr){8-9}
$N$ & $F$ & multiplexor & table lookup & this circuit & table lookup & this circuit & table lookup & this circuit\\
\midrule
$16$ & $39$ & $9.6 \times 10^{4}$ & $1.3 \times 10^{3}$ & $1.5 \times 10^{5}$ & $335$ & $33{,}666$ & $210$ & $4{,}454$\\
$64$ & $41$ & $1.7 \times 10^{6}$ & $4.9 \times 10^{3}$ & $1.7 \times 10^{5}$ & $1{,}235$ & $37{,}116$ & $630$ & $4{,}844$\\
$256$ & $43$ & $2.9 \times 10^{7}$ & $1.9 \times 10^{4}$ & $1.8 \times 10^{5}$ & $4{,}835$ & $40{,}734$ & $2{,}310$ & $5{,}250$\\
$1024$ & $45$ & $5.1 \times 10^{8}$ & $7.7 \times 10^{4}$ & $2.0 \times 10^{5}$ & $19{,}235$ & $44{,}424$ & $9{,}030$ & $5{,}672$\\
$2048$ & $46$ & $2.1 \times 10^{9}$ & $1.5 \times 10^{5}$ & $2.1 \times 10^{5}$ & $38{,}435$ & $46{,}427$ & $17{,}990$ & $5{,}889$\\
$4096$ & $47$ & $8.7 \times 10^{9}$ & $3.1 \times 10^{5}$ & $2.2 \times 10^{5}$ & $76{,}835$ & $48{,}374$ & $35{,}910$ & $6{,}110$\\
\bottomrule
\end{tabular}
\end{table*}

\paragraph{Comparison with tabulated angles.} With the error of
Theorem~\ref{thm:main}, we compare the circuit with the multiplexor and the
table lookup of Section~\ref{sec:problem} at a common accuracy $\delta$, a bound
on $\max_{\bm k}\delta(\bm k)$, and list the estimates in
Table~\ref{tab:options}. For the circuit, we take
$F = \lceil \log_2(6N/\delta) \rceil$ from the measured bound, an observation
for $N \le 256$ that we extrapolate to larger $N$. For the lookup,
$b = \lceil \log_2(2\pi/\delta) \rceil$ bits per angle suffice, about $\log_2 N$
fewer than $F$, since the tabulated angles are exact before rounding and are not
affected by the magnification of short vectors (Section~\ref{sec:error}). The
lookup is costed with the formulas of Berry et
al.~\cite[Sec.~3.2]{berry2019qubitization} for clean ancillas, with about $3b$
further Toffoli gates to apply its rotations by phase-gradient
addition~\cite{gidney2018halving}. T gates are counted as $4$ per Toffoli
gate~\cite{jones2013low} and $3\log_2(1/\epsilon)$ per rotation synthesized to
accuracy $\epsilon$~\cite{ross2016optimal}, with the synthesis errors together
at most $\delta$; a controlled rotation is written as two single-qubit
rotations and two CNOT gates, and so counts as two rotations. We take $\delta = 1.96 \times 10^{-10}$, for which $b = 35$
and $F = 45$ at $N = 1024$.

We draw three conclusions from Table~\ref{tab:options}.
\begin{itemize}
\item \textbf{Multiplexor:} its T count is below that of the circuit only up
to $N = 16$; beyond that, it grows as $N^2$ with the $3N^2$ rotations, to
$5.1 \times 10^8$ at $N = 1024$.
\item \textbf{Table lookup:} its T count is the smallest at every $N$ up to
$2048$. At $N = 1024$, its Toffoli count is $19{,}235$, $2.3$ times smaller
than that of the circuit, but it has $9{,}030$ work qubits, against $5{,}672$.
Its Toffoli count grows as $N$, and it would grow as $N^{3/2}$ for the $N^3$
wavenumbers of a three-dimensional mesh.
\item \textbf{This circuit:} its Toffoli count grows with $N$ only through $F$,
by about $1{,}800$ per doubling of $N$, and its T count is the smallest from
$N = 4096$. The synthesis of its $93$ rotations, $184$ single-qubit rotations
once each controlled rotation is written as two, accounts for $21{,}956$ T gates
at $N = 1024$, about $11$ percent of its total.
\end{itemize}
The crossover at $N = 4096$, where the circuit becomes the cheapest, rests on
two estimates: the published cost formulas
of the lookup, and the measured bound $6N\,2^{-F}$ extrapolated beyond
$N = 256$. Since the measured error for $N \ge 16$ is at most
$1.89\,N\,2^{-F}$ (Section~\ref{sec:error}), the extrapolation is more likely
to overstate the cost of the circuit than to understate it. Every count and
error of this section and Section~\ref{sec:error} is computed by the code of
the repository, which we describe next.

\section{Implementation}\label{sec:implementation}

The circuit of Sections~\ref{sec:part1} and~\ref{sec:part2}, with the error
and cost estimates of Sections~\ref{sec:error} and~\ref{sec:cost}, is
implemented in
\pkgname{}, an open-source repository at
\url{https://github.com/UW-ERSL/QuantumPoissonHomogenization}. Its package
requires NumPy, SciPy, and Qiskit, and its scripts also require Matplotlib.
The code of this paper is in three layers.
\begin{itemize}
\item \textbf{The subpackage \texttt{arithmetic}:} in the package
\texttt{\libname}, \texttt{revcirc.py} holds the reversible fixed-point arithmetic, with the adders
of Gidney~\cite{gidney2018halving} and CORDIC in rotation and vectoring mode,
and a simulator that runs a circuit on every basis input at once, bit by bit;
\texttt{symbol.py} holds Part 1 and the whole circuit, \texttt{tree.py} holds
Part 2 with the counts of its rotation stage, and \texttt{poisson.py} holds the
configuration of this paper, \texttt{poisson\_isometry}.
\item \textbf{The estimates of the alternatives:} \texttt{alternatives.py}
holds the cost estimates of the multiplexor and the table lookup.
\item \textbf{Scripts:} in the folder \texttt{papers/multiplexed},
\texttt{makeTables.py} and \texttt{makeFigures.py} write every table and figure
of the paper, after asserting every number the text quotes about them;
\texttt{makeTables.py listings} checks the output of
Listings~\ref{lst:circuit} to~\ref{lst:options} against the output printed
here, and \texttt{tutorial.ipynb} presents the three listings in order.
\end{itemize}

The simplest use of the package is the configuration of the abstract. In
Listing~\ref{lst:circuit}, we build the circuit at $N = 32$ and $F = 32$,
simulate it bit by bit for every wavenumber $\bm k \ne \bm 0$, and compare the
prepared vector with $\bm c(\bm k)/\norm{\bm c(\bm k)}_2$. The simulation also
reports whether the work register returns to $|0\rangle$ and whether the bits
of $\bm k$ are restored, which is what allows the circuit to be used inside a
block encoding. Each quantity is one function call in the package.

\begin{lstlisting}[caption={The circuit at $N = 32$ and $F = 32$, simulated bit by bit at every wavenumber.},label={lst:circuit},columns=fixed,basicstyle=\ttfamily\scriptsize]
import numpy as np
from quantumpoissonhomogenization.arithmetic import (
    poisson_isometry, exact_unit)

sv = poisson_isometry(n=5, F=32)       # N = 32, F = 32
amp, vreg, vex, _, _, ck = sv.simulate()   # every k
err = np.linalg.norm(amp - exact_unit(vex), axis=1)
r = sv.tree.rotation_counts()
tof = sum(sv.toffoli().values()) + r["toffoli"]

print(f"wavenumbers      = {len(err)}")
print(f"bits left set    = {ck['work_bits_left_set']}")
print(f"inputs restored  = {ck['inputs_restored']}")
print(f"max |error|      = {err.max():.1e}")
print(f"6 N 2^-F         = {6 * sv.N * 2.0**-sv.F:.1e}")
print(f"Toffoli gates    = {tof:,}")
print(f"ctrl. rotations  = {r['controlled_ry']}")
\end{lstlisting}

\begin{lstlisting}[numbers=none,frame=none,backgroundcolor=\color{white},columns=fixed,language={},basicstyle=\ttfamily\scriptsize]
----- output --------------
wavenumbers      = 1023
bits left set    = 0
inputs restored  = True
max |error|      = 9.0e-09
6 N 2^-F         = 4.5e-08
Toffoli gates    = 23,089
ctrl. rotations  = 65
\end{lstlisting}
\noindent The work register returns to $|0\rangle$ at all $1{,}023$
wavenumbers, and the largest error, $9.0 \times 10^{-9}$, is below the measured
bound $6N\,2^{-F} = 4.5 \times 10^{-8}$ of Section~\ref{sec:error}. The counts
are those of Theorem~\ref{thm:main} at $F = 32$.

In Listing~\ref{lst:circuit}, the circuit is checked at all wavenumbers at
once. In Listing~\ref{lst:example}, we follow one wavenumber, $\bm k = (3, 1)$
at $N = 16$ and $F = 12$, the example of Sections~\ref{sec:part1}
and~\ref{sec:part2}. We print the integers $Z$ that Part 1 writes into the
registers of $a$, $b$, and $\zeta$, and the vector that Part 2 prepares from
them.

\begin{lstlisting}[caption={The example of Sections~2 and~3: one wavenumber, $\bm k = (3, 1)$, at $N = 16$ and $F = 12$.},label={lst:example},columns=fixed,basicstyle=\ttfamily\scriptsize]
import numpy as np
from quantumpoissonhomogenization.arithmetic import (
    poisson_isometry, exact_unit)

sv = poisson_isometry(n=4, F=12)       # N = 16, F = 12
amp, vreg, vex, _, _, _ = sv.simulate()
k1, k2 = 3, 1
i = k1 * sv.N + k2 - 1       # k = 0 is skipped
Z = np.round(vreg[i, :3] * [1, 1, 3**0.5] * 2**sv.F)
exact = exact_unit(vex)[i]
d = np.linalg.norm(amp[i] - exact)

print(f"integers of a, b, zeta = {Z.astype(int)}")
print(f"prepared = {np.round(amp[i], 5)}")
print(f"exact    = {np.round(exact, 5)}")
print(f"error    = {d:.1e}")
\end{lstlisting}

\begin{lstlisting}[numbers=none,frame=none,backgroundcolor=\color{white},columns=fixed,language={},basicstyle=\ttfamily\scriptsize]
----- output --------------
integers of a, b, zeta = [2229  663  442]
prepared = [0.94709 0.28202 0.10835 0.10835]
exact    = [0.94703 0.28192 0.10876 0.10876]
error    = 5.9e-04
\end{lstlisting}
\noindent The integers are those of the bit strings of
Equation~\eqref{eq:example}; for instance, $2229$ is
\texttt{0000100010110101}, the bit string of $a$. The prepared vector and its
error, $5.9 \times 10^{-4}$, are those of Equation~\eqref{eq:example3}.

Listings~\ref{lst:circuit} and~\ref{lst:example} concern the circuit at one
size. In Listing~\ref{lst:options}, we build it at $F = 45$ for $N = 16$ to
$1024$ and print its Toffoli count and work register, with the number $3N^2$ of
angles that the two standard constructions of Section~\ref{sec:problem} must
tabulate.

\begin{lstlisting}[caption={The Toffoli count and work register of the circuit at $F = 45$ for $N = 16$ to $1024$, against the $3N^2$ tabulated angles.},label={lst:options},columns=fixed,basicstyle=\ttfamily\scriptsize]
from quantumpoissonhomogenization.arithmetic import (
    poisson_isometry)

for n in (4, 6, 8, 10):                # N = 16 to 1024
    sv = poisson_isometry(n, F=45)
    r = sv.tree.rotation_counts()
    tof = sum(sv.toffoli().values()) + r["toffoli"]
    work = sv.c.n - 2 * n + r["temporaries"]
    print(f"N = {2**n:4d}: Toffoli {tof:,},"
          f" work {work:,}, table {3 * 4**n:,}")
\end{lstlisting}

\begin{lstlisting}[numbers=none,frame=none,backgroundcolor=\color{white},columns=fixed,language={},basicstyle=\ttfamily\scriptsize]
----- output --------------
N =   16: Toffoli 44,424, work 5,672, table 768
N =   64: Toffoli 44,424, work 5,672, table 12,288
N =  256: Toffoli 44,424, work 5,672, table 196,608
N = 1024: Toffoli 44,424, work 5,672, table 3,145,728
\end{lstlisting}
\noindent The Toffoli count and the work register are those of
Theorem~\ref{thm:main} and Table~\ref{tab:cost} at every $N$, while the table
grows as $3N^2$, to more than three million angles at $N = 1024$. At a fixed
accuracy $\delta$, the circuit grows with $N$ only through $F$, as in
Table~\ref{tab:options}.

Listings~\ref{lst:circuit} to~\ref{lst:options} run from the folder
\texttt{papers/multiplexed} in a few seconds each. The two scripts regenerate
every table and figure of the paper: \texttt{python makeTables.py} in about
$15$ seconds and \texttt{python makeFigures.py} in about $15$ seconds. With
the code and the results it reproduces in hand, we summarize the paper in
Section~\ref{sec:concl}.

\section{Conclusions}\label{sec:concl}

The circuit prepares the Fourier block of the periodic Poisson isometry for all
$N^2$ wavenumbers at once, computing each vector from the bits of its
wavenumber instead of from a table of angles. Its gate count depends on the
number $F$ of fractional bits only, and $N$ affects the cost only through the
precision: since the measured error is at most $6N\,2^{-F}$, one more
fractional bit is needed for a fixed accuracy each time $N$ doubles.

\paragraph{Cost.} At $N = 1024$ and $F = 45$, the circuit uses $44{,}424$ Toffoli gates and $91$ controlled
rotations, against $3N^2 = 3.1 \times 10^6$ rotations for a multiplexor of
standard state preparations. With a QROM lookup of tabulated angles, however,
fewer T gates are needed at every $N$ up to $2048$, at the accuracy of
Table~\ref{tab:options}, and $2.3$ times fewer Toffoli gates at $N = 1024$, although
more work qubits from $N = 1024$ (Table~\ref{tab:options}). The advantage of
the circuit is therefore asymptotic: its cost grows with $N$ only through $F$,
whereas that of the lookup grows as $N$ in two dimensions and as $N^{3/2}$ in
three, so in these estimates the circuit is the cheaper of the two from
$N = 4096$. In three dimensions, the cost of the lookup grows faster, so the
crossover would occur at a smaller $N$; it has not been computed, since the
circuit for the longer vector has not been constructed. Within the circuit, the
Toffoli count grows as $20F^2$, and $57$ percent of it is in the two runs of
rotation mode of Part 1. Beyond the Toffoli count, the larger cost is space: the work
register holds $2F^2 + 35F + 47 = 5{,}672$ qubits at $F = 45$, about $280$ times
the $20$ qubits of the wavenumber, mostly the shifted copies that each CORDIC
step keeps for reversibility.

\paragraph{Error.} The choice of $F$, on which this cost depends, is set by the
accuracy required of the prepared vector, that is, by a bound on the error
$\delta(\bm k)$ between $\mathcal Q(\bm k)|0\rangle$ and
$\bm c(\bm k)/\norm{\bm c(\bm k)}_2$ over all wavenumbers. In
Proposition~\ref{prop:error}, we prove that this error is at most a constant
times $F N\,2^{-F}$, which fixes its form; no value of the
constant follows that could be used to choose $F$. We therefore choose $F$ from
the measured bound $6N\,2^{-F}$, an observation over $42$ cases with
$N \le 256$, not a theorem. The bound is set by the smallest meshes: for
$N \ge 16$ the measured error is at most $1.89\,N\,2^{-F}$, so about $1.7$
more bits are used than these cases require when $F$ is chosen from
$6N\,2^{-F}$. The factor $N$ is due to the short vectors near $\bm k = \bm 0$,
whose norm is as small as $\sin(\pi/N)$. These vectors are also the reason
that about $\log_2 N$ more bits are needed for the circuit than for a table
lookup. Since the extra bits are due to these few vectors, a combination of the
two is possible, with the short vectors near $\bm k = \bm 0$ prepared from
a table and the rest by the circuit, so that fewer bits would be needed.

\paragraph{Generality.} Beyond a combination with a table, the two parts of the
circuit apply to other vectors. Part 2 does not depend on how its input is
computed: it
prepares the normalized vector from any entries held in registers, with a known-angle
node wherever two entries have a fixed ratio. Part 1, in turn, applies to
entries that are
linear combinations of cosines and sines of angles linear in the wavenumber,
to which any trigonometric polynomial in $\phi_1$ and $\phi_2$ is reduced by
sum to product; one run of rotation mode is needed for each additional
angle.

\paragraph{Future work.} The same two parts apply to the longer vectors of
other problems, and these are the first extension: for three dimensions, other
elements, and vector-valued problems such as elasticity, the tree has more
levels, and the circuits and their crossover with the table lookup remain to be
computed. For the present circuit, the number of fractional bits could be
reduced by the combination with a table for the short vectors near $\bm k = \bm 0$. Finally,
the rotation stage is counted here but not simulated gate by gate, and the
table lookup is costed from published formulas but not built; both would
complete the comparison of Table~\ref{tab:options}.
\subsection*{Acknowledgments}
The author acknowledges the Vilas Associate Grant from the University of
Wisconsin Graduate School.

\subsection*{Conflicts of Interest}
The author declares no conflicts of interest.

\subsection*{Data Availability Statement}
The code developed in this work is available as an open-source repository at \url{https://github.com/UW-ERSL/QuantumPoissonHomogenization}, where the folder \texttt{papers/multiplexed} holds the scripts that reproduce every table and figure of this paper.

\subsection*{Use of AI Tools}
The author used generative AI assistants, specifically, Claude Opus 5.5 (Anthropic) during the preparation of this manuscript. The tools were used for code development and drafting of text. All content was reviewed, verified, and edited by the author, who takes full responsibility for the accuracy and integrity of the work.

{\footnotesize
\bibliographystyle{unsrt}
\bibliography{MultiplexedRef}}
\end{document}